\documentclass{article}
\usepackage{spconfa4,amsmath,amssymb,graphicx,enumitem,booktabs,xcolor,colortbl,multirow}

\definecolor{rowgray}{gray}{0.93}
\definecolor{rowblue}{rgb}{0.88,0.93,0.98}

\title{SGCT: Spherical GCN-Transformer for Acoustic Source Counting on Time series of Steered Response Functions}
\name{Bilal Onur Eskili, H\"useyin Hac{\i}habibo\u{g}lu}
\address{Graduate School of Informatics, Middle East Technical University (METU), Ankara, T\"urkiye\\
\texttt{\{onur.eskili, hhuseyin\}@metu.edu.tr}}

\begin{document}
\raggedbottom
\maketitle
\begin{abstract}
Estimating the number of concurrent sound sources is a fundamental step for spatial audio processing, yet it remains challenging in highly reverberant environments. While recent deep learning methods utilize spherical microphone arrays, they predominantly rely on magnitude-only spatial power maps, discarding the phase information of the incident sound field. We propose SGCT (Spherical GCN-Transformer), an end-to-end architecture that estimates source counts directly from complex-valued Steered Response Functional (SRF) maps. The model projects the SRF onto a HEALPix-discretized sphere, using a Graph Convolutional Network (GCN) to capture spatial geometry and a Transformer encoder to model temporal dynamics across frames. Experimental results on simulated reverberant scenes demonstrate that retaining phase information and leveraging spherical graph convolutions yields a macro F1 score of 0.919, significantly outperforming classical estimators and magnitude-only baselines, particularly for high source counts.
\end{abstract}

\section{Introduction}
\label{sec:intro}
Estimating the number of concurrently active sound sources is a critical prerequisite
for downstream spatial audio tasks, including direction-of-arrival (DOA) estimation,
source separation, and speaker diarization, all of which either require the source
count as an explicit input or benefit measurably from it as prior
knowledge~\cite{hu2010, pavlidi2013}.
Counting is particularly difficult in reverberant indoor environments: each additional
active source multiplies the number of image sources generated by room reflections,
so the spatial complexity of the scene grows non-linearly with source count.
Most existing approaches, classical and data-driven alike, adopt a far-field assumption
that models the sound field as a superposition of plane waves~\cite{pavlidi2013,
varanasi2020}. This assumption breaks down in near-field indoor settings such as
conferencing systems, human-robot interaction, and indoor surveillance, where
spherical wave propagation cannot be ignored~\cite{kumar2016, ping2020}.

Spherical microphone arrays (SMAs) provide unobstructed $360^\circ$ spatial
coverage and are well suited to full-space acoustic scene analysis.
The \textit{steered response functional} (SRF), formalized within the spherical
harmonic decomposition framework in~\cite{coteli2019}, computes the complex-valued output of a maximally directive beam at a given time-frequency bin steered to each direction on the sphere.

While the \textit{steered response power} (SRP)~\cite{dibiase2001} which is the squared magnitude of the beamformer output yielding a real-valued spatial power map and discarding the instantaneous complex phase is more widely used in downstream tasks, SRF carries more information as it preserves both the amplitude and phase of the incident sound field. We hypothesize that this retained phase is a discriminative spatial cue for source counting that prior deep learning approaches have not exploited as a primary input feature, and  validate this hypothesis through a controlled magnitude-vs-complex
ablation (Section~\ref{sec:results}).

To represent the spherical SRF field as a structured input for graph-based learning,
we project it onto a \textbf{HEALPix}-discretized sphere~\cite{gorski2004}, which
provides equal-area pixelization with near-uniform eight-neighbor connectivity and
avoids the polar oversampling of equiangular grids.
HEALPix has been adopted both for SMA-based source localization~\cite{coteli2019,
coteli2021} and as the sampling basis for deep learning on spherical spatial audio
maps~\cite{zhong2022, mendoza2026}, though all prior audio work operates on
magnitude-only SRP input rather than the full complex SRF.

Existing deep learning approaches to spatial audio largely operate on SRP-PHAT
power maps fed into CNNs or CRNNs for source DOA estimation~\cite{srpdnnssl,
gammatonecnn, srpdnn, denseunet}.
For joint sound event localization and detection, SELDnet~\cite{adavanne2019} and
its successors recover source count implicitly from per-class binary activity
predictions rather than optimising for counting accuracy as a direct objective.
Dedicated model-based source counting methods such as nonparametric Bayesian spatial
clustering~\cite{walter2015} address counting directly but require hand-tuned priors
and carry no learned component.
The most architecturally related prior work applies a DeepSphere graph-convolutional
recurrent network to SRP-PHAT maps for real-time source tracking~\cite{zhong2022},
showing that spherical graph structure is an effective inductive bias for spatial audio.

We propose SGCT (Spherical GCN-Transformer), an end-to-end architecture
that processes a time-series of complex-valued SRF maps projected onto a HEALPix graph. A HEALPix Graph Convolutional Network encodes the spherical spatial structure of each frame, and a Transformer encoder models temporal context across frames to distinguish concurrent sources from their multipath artifacts (i.e.~early reflections and reverberation). 

\section{Method}
\label{sec:method}

\subsection{Problem Formulation}
\label{ssec:signal}
Consider a rigid spherical microphone array of radius $r_a$ with $D$ microphones.
The captured pressures are decomposed into spherical harmonic (SH) coefficients $a_{nm}(k)$ up to order $N$~\cite{rafaely_fundamentals_2015}.
Applying a maximum-directivity beamformer in the equalized SH domain~\cite{coteli2021} yields the steered response functional (SRF) at wavenumber $k$:
\begin{equation}
  y_N(k,\Omega) = \sum_{n=0}^{N}\sum_{m=-n}^{n}
    \frac{a_{nm}(k)}{4\pi i^n b_n(kr_a)} Y_n^m(\Omega),
  \label{eq:srf}
\end{equation}
where $b_n(kr_a)$ is the rigid-sphere modal strength coefficient~\cite{rafaely_fundamentals_2015} and $Y_n^m$ are the spherical harmonics.

For a scene comprising $S$ simple source components at a fixed narrowband frequency $f$ ($k = 2\pi f/c$), the spherical harmonic addition theorem reduces~\eqref{eq:srf} to a superposition of spherical Dirichlet kernels ~\cite{olgun_parametric_2026} :
\begin{equation}
  y_N(\Omega,t) = \frac{N+1}{4\pi}\sum_{s=1}^{S_t} p_s(t) P_N^{(1,0)}(\cos\Theta_{s,\Omega})+\eta,\\
\label{eq:srf_legendre}
\end{equation}
where $p_s(t)\in\mathbb{C}$ is the complex-valued narrowband pressure amplitude of the plane wave component $s$ at time $t$. The term $\Theta_{s,\Omega}$ is the angle between the direction of source $s$ and the steering direction $\Omega$, and $P_N^{(\alpha,\beta)}(\cdot)$ is the Jacobi polynomial of degree $n$ with shape parameters $\alpha=1$ and $\beta = 0$. The diffuse field that comprises components in the reverberant field are combined into the term $\eta$. Notice that these $S$ components include not only the $c_t$ sound sources in the scene at time $t$ but also their salient reflections.


The SRF is by definition continuous on the unit sphere and complex-valued. Practical applications require sampling SRF on the unit sphere. This is achieved in this work by calculating SRF at a finite number of directions on the HEALPix grid~\cite{gorski2004}. As neural networks typically struggle to unwrap polar phase representations due to the discontinuity at $2\pi$, and also the phase ambiguity when magnitude is zero, we store the SRF as two real Cartesian channels, i.e.~the  real and imaginary parts at each HEALPix pixel and at each time frame.

The problem for which we present a solution to in this paper can then be stated as follows. Given snapshots of the sound field in the form of $T$ sequential frames of SRFs $\{y_N(\Omega_p, l)\}_{p,l}$ sampled on a HEALPix grid of $P$ pixels stored as $\mathbf{X} \in \mathbb{R}^{2\times P\times T}$, estimate the number, $c_t$ of active sources per frame.

\subsection{SRF as Signals on a Graph}
\label{ssec:healpix}

The 2-sphere does not admit any distortion-free 2D grid parameterization, and rotations of the sphere do not correspond to translations in any such parameterization, so translation-equivariant 2D CNNs cannot capture the inductive bias regarding the rotational structure of the domain. Instead, we treat the SRF sampled on the HEALPix grid as a graph signal defined on the vertices of an undirected graph, with edges connecting each pixel to its topological neighbors (i.e.~employing the 8-neighbour topology). This representation is similar to the approach taken in ~\cite{perraudin_deepsphere_2019,defferrard2020}. More specifically, we discretize the SRF on the unit sphere using the HEALPix grid with $N_{\text{side}}=4$, yielding $P=12N_{\text{side}}^2=192$ equal-area pixels.

The graph is specified by its adjacency matrix $\mathbf{A} \in \{0,1\}^{P\times P}$. Adding a self-loop to every pixel (i.e.~vertex) such that $\tilde{\mathbf{A}}=(\mathbf{A}+\mathbf{I})$, and applying symmetric normalization~\cite{kipf2017}, we have:
\begin{equation}
  \hat{\mathbf{A}} = \mathbf{D}^{-1/2}\tilde{\mathbf{A}}\mathbf{D}^{-1/2},
  \label{eq:gcn_norm}
\end{equation}
where $\mathbf{D}$ is the diagonal degree matrix of $\tilde{\mathbf{A}}$. While this construction does not admit equivariance under $SO(3)$ it does admit equivariance under the finite symmetry group of the HEALPix pixelization.

\subsection{SGCT Architecture}
\label{ssec:architecture}

\begin{figure*}[t]
  \centering
  \includegraphics[width=0.78\textwidth]{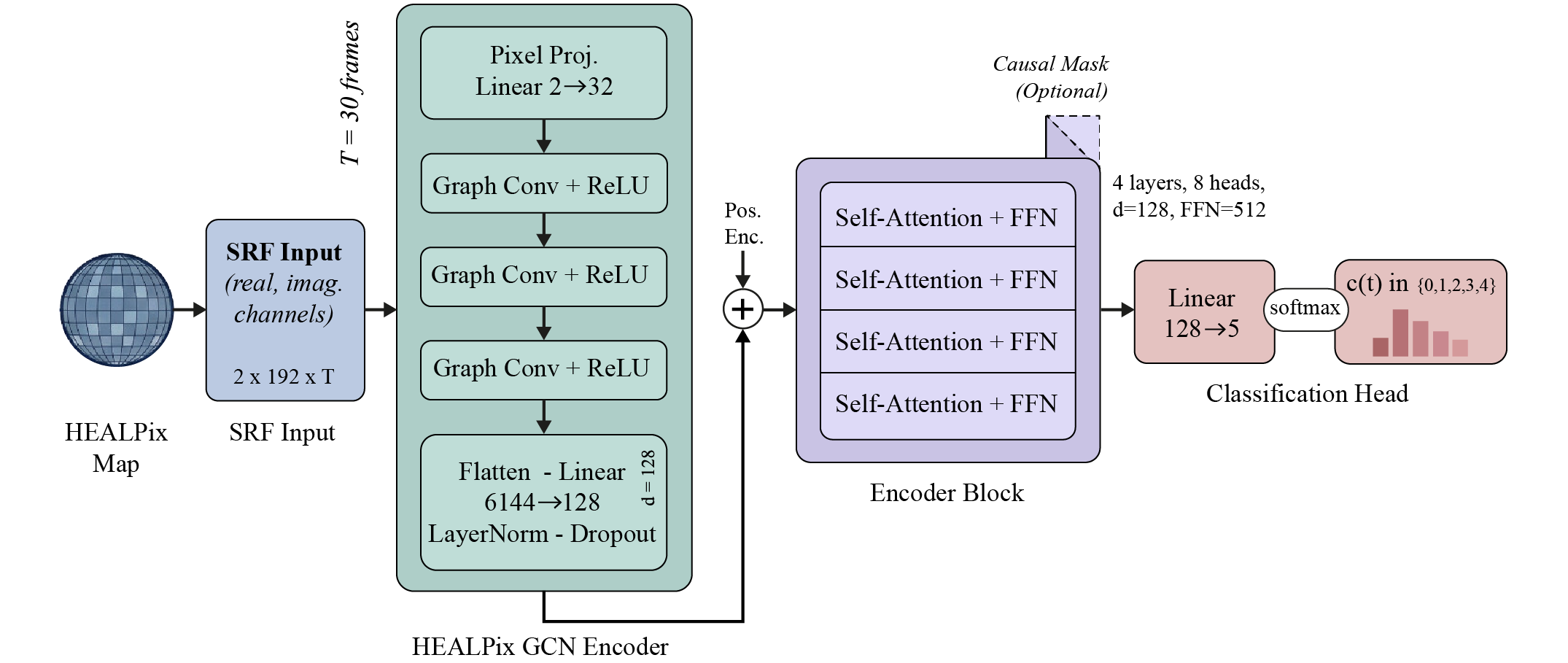}
 \caption{SGCT architecture. A HEALPix GCN encodes SRF maps ($2\!\times\!192\!\times\!T$) into per-frame $d{=}128$ embeddings; a Transformer (4 layers, 8 heads) classifies source counts $c(t)\in\{0,\ldots,4\}$ (causal mask, dashed, enables streaming inference).}   
  \label{fig:architecture}
\end{figure*}

SGCT maps $\mathbf{X}$ to per-frame source count estimates $c_t$ through three stages: (i) a HEALPix GCN encoder treats each SRF frame as a graph signal on the sphere and extracts a geometry-aware embedding, (ii) a Transformer encoder models temporal dependencies across a sequence of SRF frames, and (iii) a linear classification head produces the per-frame source count $c_t\in{}\{0,1,2,3,4\}$.

HEALPix GCN encoder encodes each frame independently. A shared per-pixel linear layer first maps the two-channel SRF input to $d_{\text{gcn}}$ features, yielding $\mathbf{H}^{(0)} \in \mathbb{R}^{P\times d_{\text{gcn}}}$.
These are updated through $L$ graph convolutional layers~\cite{kipf2017}:
\begin{equation}
  \mathbf{H}^{(l+1)} = \mathrm{ReLU}\left(\hat{\mathbf{A}} \mathbf{H}^{(l)} \mathbf{W}^{(l)} + \mathbf{b}^{(l)}\right),
  \label{eq:gcn_layer}
\end{equation}
where $\mathbf{W}^{(l)} \in \mathbb{R}^{d_{\text{gcn}}\times d_{\text{gcn}}}$ and $\mathbf{b}^{(l)} \in \mathbb{R}^{d_{\text{gcn}}}$ are learnable weights and biases,
With $L=3$, the 3-ring neighborhood on the $N_{\text{side}}=4$ grid provides a receptive field wide enough to capture the $\pi/4$ mainlobe of the 4th-order SRF without excessive spatial smoothing.
The node representations are flattened across pixels and projected to $\mathbb{R}^{d_h}$ via a linear layer, layer normalization, and dropout, yielding the per-frame embedding $\mathbf{h}_t$.
We set $d_{\text{gcn}}=32$, $L=3$, and $d_h=128$.

The sequence $(\mathbf{h}_1,\ldots,\mathbf{h}_T)$ is augmented with a learned positional encoding and processed by a 4-layer Transformer encoder~\cite{vaswani2017} with 8 heads and feedforward dimension $4d_h$.
A linear layer then maps each output $\mathbf{h}_t' \in \mathbb{R}^{d_h}$ to 5 logits corresponding to classes $\{0,\ldots,4\}$.

\section{Evaluation}
To systematically isolate each architectural contribution, we evaluate all four combinations of spatial encoder \{HEALPix GCN, linear projection\} and temporal encoder \{Transformer, GRU~\cite{cho2014}\}, yielding eight configurations in total when crossed with two inference modes. 

In the \textit{non-causal} mode, the Transformer attends over all $T$ frames simultaneously (or a bidirectional GRU processes the sequence in both directions), making it suitable for offline post-processing where the full observation window is available. In the \textit{causal} mode, an upper-triangular attention mask confines each frame $t$ to its causal history $\{1,\ldots,t\}$ (or equivalently, a unidirectional GRU is used) enabling low-latency streaming inference.

\subsection{Dataset and Simulation Setup}
\label{ssec:dataset}

Due to the lack of a dataset that has an adequate coverage, the model was trained and tested on synthetic data. For this, we generated 500000 synthetic scenes using the image source method via the \texttt{pyroomacoustics} Python library~\cite{scheibler2018} in an $8\times6\times3.5$ m room with a fixed absorption coefficient of $0.3$. The SRFs contained the sources and their first-order reflections. A fixed observation point was placed at the room centroid and one to four point sources were positioned at random locations per simulated scene.  To ensure signal diversity, the complex amplitude $p_s(t)$ of each active source was modeled independently, with its magnitude sampled uniformly from the interval $[0.5, 1.5]$ and its phase from $[0, 2\pi)$. 

The SRF is synthesized directly from~\eqref{eq:srf_legendre} at an analysis frequency of $f=1000$ Hz with SH order $N=4$ taking into account distance attenuation. The resulting SRF is sampled on the HEALPix grid ($N_{\text{side}}=4$, $P=192$). 


Each scene spans $T=30$ frames with total duration
$57.73 \pm 9.55$\,ms ($\sim\!1.99$\,ms/frame).
Sources are independently active or silent per frame, so silence frames ($c_t{=}0$) arise naturally in multi-source scenes, yielding an imbalanced class distribution of approximately $31/23/18/15/12\%$ for $c_t=0,\ldots,4$. The dataset is split $70/15/15$ by scene, with identical configurations across all methods.
\textbf{Training.} All learned models are optimized with a weighted cross-entropy loss using inverse-frequency class weights $w_c \propto 1/n_c$ normalized to $\sum_c w_c = C$ with $C=5$, which preserves the unweighted loss scale while upweighting rare classes. We use AdamW with linear warmup followed by cosine annealing learning-rate decay.
\textbf{Hyperparameter Optimization.} To ensure a fair comparison, all deep learning architectures underwent a systematic hyperparameter search over network depth, layer widths, and dropout rates using the validation set. The models evaluated represent the top-performing configurations identified during this process.
\subsection{Baselines}
\label{ssec:baselines}
We compare against two classical per-frame estimators and two frame-level MLPs differing only in input representation.  

\textbf{SRP-PHAT-IPC}~\cite{dibiase2001, valin2007} is a deterministic per-frame
estimator. The SRP at each HEALPix pixel is thresholded, and peaks are
iteratively detected and suppressed. We adapt the iterative peak cancellation
of~\cite{valin2007} by applying a spatial suppression radius $r_{\text{sup}}$ 
directly on the HEALPix sphere rather than in the cross-correlation domain.
We select the best of 78 configurations (three thresholding strategies, 
$r_{\text{sup}} \in [20^\circ, 45^\circ]$) using validation active-frame macro F1.

\textbf{W-CRP-IGMM}~\cite{walter2015} clusters SRP-weighted HEALPix pixels via a weighted Chinese Restaurant Process. We adapt its 1D formulation to the sphere using an isotropic spherical Student's $t$-distribution. Source counts are extracted by pruning clusters exceeding $10\times$ the minimum variance~\cite{walter2015}, and merging those within $15^\circ$. We grid-search the degrees of freedom ($\nu\!\in\!\{3,5,10\}$) and prior spread ($\sigma_0\!\in\!\{15^\circ,20^\circ,30^\circ\}$) on the validation set. Lacking explicit silence detection, classical methods are evaluated only on active frames ($c_t{\geq}1$).

\textbf{MLP-Mag} takes the per-pixel SRF magnitude as a $192$-dimensional input,
which discards phase entirely.
\textbf{MLP-ReIm} shares the same architecture and training protocol
but stacks the real and imaginary SRF channels into a $384$-dimensional
input, preserving the full complex field while omitting any spatial
graph or temporal context.
Both models consist of stacked Linear--BatchNorm--ReLU--Dropout
blocks followed by a $5$-class linear head; depth, width, and dropout
are selected on the validation set, yielding three hidden layers of
$512$--$256$--$128$ units with dropout $0.1$ for MLP-ReIm and $0.3$
for MLP-Mag.
The MLPs are evaluated on all frames, with active-frame macro~F1
also reported for comparison with the classical baselines.

\subsection{Evaluation Metrics}
\label{ssec:metrics}
Our primary metric is \emph{macro F1}, the unweighted mean of per-class
F1 across the five count classes, which is robust to the per-frame
class imbalance. We additionally report \emph{active-frame macro F1},
computed only on frames with $c_t{\geq}1$, enabling direct comparison
with classical baselines that cannot output $c_t{=}0$ by construction.
Count quality is further summarized by the \emph{mean absolute error}
(MAE), while per-class F1 exposes class-specific failure modes.

\section{Results}
\label{sec:results}
All methods use the same $70/15/15$ scene split. To ensure performance gaps reflect true architectural advantages rather than tuning discrepancies, all reported models are the top configurations from our hyperparameter search. Results on the $75{,}000$-scene test set are in Tables~\ref{tab:main} and~\ref{tab:perclass}.

\begin{table}[t]
  \centering
\caption{Source counting on the $75000$-scene test set
  ($2.25$M per-frame predictions).
  Best per column in \textbf{bold}; C\,=\,causal mode.
  Highlighted: proposed SGCT.}
  \label{tab:main}
  \vspace{4pt}
  \small
  \setlength{\tabcolsep}{4pt}
  \renewcommand{\arraystretch}{1.15}
  \begin{tabular}{@{}lccccc@{}}
    \toprule
    Architecture & C & Macro F1 & Active F1 & MAE & Params \\
    \midrule
    \multicolumn{6}{@{}l}{\textit{Sequence models (ablation variants)}} \\[1pt]
    \rowcolor{rowblue} HEALPix\,+\,Attn  &            & \textbf{.919} & \textbf{.899} & \textbf{.057} & 1.6M \\
    \rowcolor{rowblue} HEALPix\,+\,Attn  & \checkmark & .914 & .892 & .062 & 6.5M \\
    HEALPix\,+\,GRU                      &            & .908 & .885 & .066 & 1.9M \\
    HEALPix\,+\,GRU                      & \checkmark & .905 & .881 & .069 & 4.7M \\
    Linear\,+\,Attn                      &            & .883 & .854 & .086 & 13M \\
    Linear\,+\,Attn                      & \checkmark & .885 & .856 & .084 & 19M \\
    Linear\,+\,GRU                       &            & .869 & .836 & .096 & 27M \\
    Linear\,+\,GRU                       & \checkmark & .867 & .833 & .099 & 9.7M \\
    \midrule
    \multicolumn{6}{@{}l}{\textit{Frame-level MLPs}} \\[1pt]
    MLP-ReIm  &  & .834 & .793 & .122 & 364K \\
    MLP-Mag   &  & .811 & .763 & .142 & 265K \\
    \midrule
    \multicolumn{6}{@{}l}{\textit{Classical, per-frame}} \\[1pt]
    SRP-PHAT-IPC &  & .439 & .439 & 1.124 & --- \\
    W-CRP-IGMM   &  & .384 & .384 & 1.207 & --- \\
    \bottomrule
  \end{tabular}
\end{table}

\begin{table}[t]
  \centering
\caption{Per-class F1 for non-causal variants.
  Classical methods cannot output $c{=}0$ by construction.}
  \label{tab:perclass}
  \vspace{4pt}
  \small
  \renewcommand{\arraystretch}{1.15}
  \setlength{\tabcolsep}{4pt}
  \begin{tabular}{@{}lccccc@{}}
    \toprule
    Method & $c{=}0$ & $c{=}1$ & $c{=}2$ & $c{=}3$ & $c{=}4$ \\
    \midrule
    SRP-PHAT-IPC     & ---   & .667 & .401 & .278 & .409 \\
    \rowcolor{rowgray} MLP-ReIm         & 1.000 & .980 & .857 & .611 & .722 \\
    HEALPix\,+\,GRU  & 1.000 & .993 & .936 & .792 & .818 \\
    \rowcolor{rowblue} \textbf{SGCT} & \textbf{1.000} & \textbf{.995} & \textbf{.949} & \textbf{.817} & \textbf{.837} \\
    \bottomrule
  \end{tabular}
\end{table}

It may be observed that SGCT in non-causal mode achieves macro~F1 $0.919$, active~F1 $0.899$, and MAE~$0.057$. Its causal variant can reach $0.5\%$ in macro~F1 and $0.7\%$ in active~F1 relative to the offline model. Classical estimators plateau near $0.44$ macro~F1: neither peak-and-suppress
nor weighted CRP clustering reliably resolves three or four concurrent sources
from beamformer sidelobes. A frame-level MLP on the magnitude map (MLP-Mag, $0.811$) produces the largest single gain, indicating that learning the decision boundary matters most. Switching to stacked real and imaginary input (MLP-ReIm) improves  macro~F1 by $2.3\%$ and active~F1 by $3.0\%$ at identical capacity, supporting contribution~(ii): phase is informative without any spatial or temporal model. The HEALPix GCN contributes more than the temporal encoder: at a fixed temporal model, the GCN adds $+3.6\%$ to macro~F1 over the linear projection with attention and $+3.9\%$ with a GRU; at a fixed spatial encoder, the Transformer adds only $+1.1\%$ (spherical) and $+1.4\%$ (linear) over the GRU.

In terms of per-class results differences concentrate at the hardest classes (Table~\ref{tab:perclass}). On $c{=}3$, SRP-PHAT-IPC scores $0.28$, MLP-ReIm $0.61$, and SGCT $0.82$; on $c{=}4$, the values are $0.41$, $0.72$, and $0.84$.

\section{Conclusion}
\label{sec:conclusion}

We introduced SGCT, an end-to-end architecture for acoustic source counting that processes complex-valued SRF maps, demonstrating that retaining the phase information provides a discriminative spatial cue lost in magnitude-only representations. Our ablation confirms that the HEALPix GCN spatial encoder drives the most substantial gain, while the Transformer temporal encoder further refines sequence-level predictions. Operating in causal and non-causal modes, SGCT achieves macro F1 up to 0.919, successfully resolving up to four concurrent sources in reverberation. Future work will extend this framework to broadband signals also evaluating the effects of physical array modal equalization on real-world recordings for diverse spatial geometries.

\newpage
\renewcommand{\baselinestretch}{0.88}
{\small
\bibliographystyle{IEEEbib}
\bibliography{refs}
}

\end{document}